\documentclass[a4paper,11pt]{article}
\usepackage[a4paper,margin=27mm,headheight=14pt]{geometry}
\usepackage[T1]{fontenc}
\usepackage{amsmath,amssymb,amsthm}
\usepackage{newtxtext}
\usepackage[varvw]{newtxmath}
\usepackage{graphicx}
\usepackage{tikz}
\usepackage{array,longtable}
\usepackage{algorithm}
\usepackage[section]{placeins}
\usepackage{flafter}
\usepackage{caption}
\usepackage{needspace}
\usepackage{url}
\usepackage[final]{microtype}
\providecommand{\Description}[1]{}

\theoremstyle{plain}
\newtheorem{paperlemma}{Lemma}
\newtheorem{papertheorem}{Theorem}
\theoremstyle{definition}
\newtheorem{paperobservation}{Observation}
\newlength{\algindent}
\newcommand{\AlgorithmLine}[4]{%
  \par\noindent\makebox[1.8em][r]{#1:\ }%
  \hspace*{#2\algindent}%
  \begin{minipage}[t]{\dimexpr\linewidth-1.8em-#2\algindent\relax}%
    \raggedright #3\if\relax\detokenize{#4}\relax\else\quad #4\fi%
  \end{minipage}\par}

\allowdisplaybreaks[1]

\newcommand{\ClaimSpace}{\par\begingroup
  \dimen0=8\baselineskip
  \vskip0pt plus\dimen0
  \penalty-100\vskip0pt plus-\dimen0
  \vskip\dimen0\penalty9999\vskip-\dimen0
  \vskip0pt\endgroup}

\begin{document}
\title{A $4/5$-Approximation Algorithm for Uniform Dial-a-Ride}
% Author order and affiliations supplied by the corresponding authors.
\author{%
  Junhui Ye\textsuperscript{1},
  Yong Chen\textsuperscript{1},
  Zhi-Zhong Chen\textsuperscript{2}\\[8pt]
  \small\textsuperscript{1} School of Mathematical Sciences,\\
  Hangzhou Dianzi University, Hangzhou, China\\[3pt]
  \small\textsuperscript{2} Division of Information System and Design,\\
  Tokyo Denki University, Hatoyama, Saitama 350-0394, Japan\\[6pt]
  \small Corresponding author: Yong Chen (\texttt{chenyong@hdu.edu.cn})
}
\date{}
\maketitle
\begin{abstract}
We study the offline problem of maximizing the number of pickup-and-delivery requests served by a single vehicle before a common deadline. Travel times form a uniform metric, each completed request earns one unit of revenue, and the vehicle carries at most one request at a time. The problem is NP-hard even under these restrictions. We present a deterministic polynomial-time $4/5$-approximation algorithm, improving the previously established $2/3$ guarantee for this setting. Our algorithm first constructs request-disjoint segments by extending chains of four and three requests, splicing short directed cycles, and rotating closed chains when useful. It then selects shorter chains and serves the planned segments within the time budget. To analyze this procedure, we establish structural properties of the residual request graph and use vertex labels and auxiliary weights to bound the number of requests in an optimal schedule. A constant-length prefix enumeration removes the auxiliary assumption that no request starts at the vehicle's origin. The final guarantee accommodates parallel request arcs as well as origin-starting requests, while requiring distinct pickup and delivery locations for each request. We also give an example attaining the $4/5$ ratio for permitted choices of the base procedure.
\end{abstract}
\par\medskip
\section{Introduction}\label{sec:intro}

This paper studies the offline, single-vehicle version of time-limited Dial-a-Ride on the uniform metric. All requests are known in advance, each completed request earns one unit of revenue, and the vehicle can carry at most one request at a time. The goal is to maximize the number of requests completed by a common deadline. Despite these simplifying assumptions, the problem is NP-hard, as shown by Anthony et al.~\cite{ref1}.

The difficulty arises because the time needed to serve a collection of requests depends on their order. After completing a request, the vehicle can immediately serve another request without traveling empty if the previous delivery location equals the next pickup location. Otherwise, an additional empty journey is required. Thus, a good schedule must identify long chains of compatible requests without making choices that prevent better combinations of the remaining requests.

\subsection{Previous work and motivation}

Anthony et al.~\cite{ref1} established a polynomial-time $2/3$-approximation for this uniform, unit-revenue problem using their \textsc{TWOCHAIN} algorithm. Its guiding rule is to prefer compatible pairs of requests over isolated requests. Their work also illustrates an obstacle to a seemingly natural improvement: prioritizing longer chains need not produce an approximation ratio close to one. They exhibit limitations of the $k$-\textsc{CHAIN} and longest-chain-first algorithms, showing that the lengths of currently available chains do not alone determine the quality of the eventual service schedule. These are limitations of the particular algorithms analyzed there, not inapproximability results for the problem itself. The uniform-metric results appeared first in a conference version~\cite{anthony2019} and were subsequently developed in~\cite{ref1}.

The problem is part of a broader family of Dial-a-Ride models with different objectives, service restrictions, and information assumptions; see the surveys of Cordeau and Laporte~\cite{cordeau2007}, Molenbruch et al.~\cite{molenbruch2017}, and Ho et al.~\cite{ho2018}. Related studies include time-limited Dial-a-Ride on general weighted graphs~\cite{ref3,anthony2024weightedgraph}, and revenue-maximizing variants in which requests arrive online~\cite{christman2017,christman2021,anthony2024sbp}. These results help place the uniform offline problem in context, but their different objectives or information models do not directly determine its best achievable approximation ratio. Orienteering is another reward-collecting routing problem~\cite{blum2007}; unlike in orienteering, completing a Dial-a-Ride request moves the vehicle from a prescribed pickup location to a prescribed delivery location.

The central question here is whether one can improve the uniform-case $2/3$ guarantee by exploiting the structure of requests \emph{left behind} after some chains have been selected. Our approach answers this question affirmatively. Rather than treating a chosen chain as fixed, we enlarge it while possible and then extract information from the residual request graph. This combination of local extension and global accounting is what makes a stronger approximation analysis possible.

\subsection{Our result}

We obtain a deterministic polynomial-time \textbf{$4/5$-approximation} for uniform, unit-revenue Dial-a-Ride. Requests are individually identified directed arcs with different pickup and delivery locations; multiple requests with the same ordered endpoints are permitted. The final algorithm also permits requests whose pickup location is the vehicle's starting location. It therefore removes two simplifying assumptions used in the analysis of the base algorithm. A direct implementation runs in $O(n^4|V|+n^9)$ time, where $n$ is the number of requests and $V$ is the set of locations.

Our base procedure, \textsc{BIDIRECTIONAL-FOURCHAIN} (BID-FC), works by selecting and extending chains of four requests, then three requests, and finally shorter chains. The full procedure, \textsc{PREFIX-FOUR-BID-FC}, enumerates a short initial service sequence and runs BID-FC on the remaining instance. The central contribution is not just the use of longer chains, but an approximation analysis that controls how those choices restrict the residual graph. The base procedure has instances and permitted choices attaining the $4/5$ ratio; this does not establish that the bound is tight for the complete prefix-extension algorithm.

\subsection{How the approximation analysis works}

BID-FC first \emph{plans} an ordered list of request-disjoint segments and then \emph{executes} that list until the deadline. During planning, its extension subroutine can add requests at either end of a selected chain, splice in a short directed cycle, or rotate a closed segment to permit a further extension. The stopping conditions have a useful consequence: after the extension subroutine finishes constructing a long segment, certain short residual cycles and incident requests can no longer interact with it. Subsequent selection rounds also remove all remaining chains of a prescribed length. These structural facts constrain what an optimal schedule can still obtain from the residual requests.

We exploit those constraints through a charging argument. Numerical labels at graph vertices encode lengths of residual request chains. They bound the blocks of residual requests that can occur between selected requests in an optimal service chain. When these bounds are added along the chain, the intermediate labels cancel, leaving a bound expressed in terms of \emph{auxiliary weights} on requests already selected. We then bound the total auxiliary weight of a completed segment using its length and endpoint labels. A separate binary-label argument handles the final two-chain stage. Combining these bounds with the time spent entering and serving completed segments yields the $4/5$ guarantee, including cases where execution ends in the middle of a segment.

The base proof assumes that no request begins at the vehicle's origin, ensuring that each newly entered segment requires one unit of empty travel. To remove this assumption, the full algorithm enumerates feasible ordered prefixes of four requests. One prefix agrees with the first four requests of an optimal schedule. After serving that prefix, an application of BID-FC to the remaining instance from an artificial origin loses at most one optimal request to account for the additional initial journey. The resulting calculation retains the $4/5$ bound. Throughout, parallel requests are treated as distinct request identities, so the structural arguments apply to the request multigraph.

\subsection{Organization}

Section~\ref{sec:1} defines the request model. Section~\ref{sec:6} gives BID-FC and its extension subroutine. Section~\ref{sec:7} develops the residual-graph analysis and proves the base guarantee. Section~\ref{sec:origin-extension} removes the simplifying assumptions concerning the origin and parallel requests. The final section discusses the scope of the result.

\section{Model and preliminaries}\label{sec:1}
Let $V$ be a finite location set, $o\in V$ the initial server location, and $D=(V,S)$ a directed request multigraph. Every arc $\alpha\in S$ is an individually identified request from $s_\alpha$ to $f_\alpha$, and $s_\alpha\ne f_\alpha$. All requests earn one unit of revenue; parallel arcs are distinct requests. Travel times form the uniform metric: movement between different locations costs one, and remaining in place costs zero. The vehicle can carry at most one request at a time and finishes each delivery before the next pickup. Requests are available at time zero, there are no individual time windows, and no return to $o$ is required.

A feasible schedule need not be a directed chain: the server may travel empty between successive requests. A chain is a special service sequence with no empty journey between successive requests, and chains will be the basic pieces selected by BID-FC. A service sequence $P=(\alpha_1,\ldots,\alpha_q)$ uses distinct request identities. Its duration from $o$ is
\[
\operatorname{dur}_o(P)=\mathbf 1[o\ne s_{\alpha_1}]+q+
\sum_{i=1}^{q-1}\mathbf 1[f_{\alpha_i}\ne s_{\alpha_{i+1}}],
\]
with duration zero for the empty sequence. A directed \emph{chain} or \emph{trail} is a sequence of requests where each request's destination is the next request's source; vertices may repeat, but request identities do not. A \emph{closed} chain starts and ends at the same vertex. The time budget $T$ may be rational. Because all journey durations are integral, we may replace it by $\lfloor T\rfloor$ without changing feasibility or the optimum. Write $m$ for the number of requests returned by the algorithm and $m^*$ for the maximum feasible number. An approximation ratio $\rho$ means $m\ge \rho m^*$.

\section{The BIDIRECTIONAL-FOURCHAIN Algorithm}\label{sec:6}

We first analyze BID-FC assuming that no request starts at the origin and no two requests have the same ordered endpoints. Section~\ref{sec:origin-extension} removes these assumptions. By the normalization in Section~\ref{sec:1}, $T$ denotes an integer throughout the base analysis. For an empty request set or $T\le1$, we have $m=m^*=0$. For $T\ge2$, the following notation and time bounds will be used.

BID-FC has two stages. During \emph{planning} (Steps~1--18 of Algorithm~\ref{alg:3}), it constructs an ordered list of request chains, called \emph{segments}, without serving any requests. Planning consists of four successive \emph{selection phases}: the \emph{4-chain phase} repeatedly selects a chain of four requests and extends it using Extend; the \emph{3-chain phase} similarly starts from chains of three requests; the \emph{2-chain phase} selects the remaining chains of two requests; and the \emph{singleton phase} appends the remaining individual requests. Each request selected for a segment is removed only from the planning copy of the request graph. In the \emph{execution} stage (Steps~19--28), the server serves the planned segments in their prescribed order until the budget is exhausted. When we say that \emph{execution completes a phase}, we mean that every segment constructed in that selection phase has been served in full.

For a segment $C$, let $V(C)$ be the set of vertices it visits, $E(C)$ its set of request edges, and $|C|$ its number of requests. Write $\operatorname{start}(C)$ and $\operatorname{end}(C)$ for its initial and final vertices. A segment is open when these vertices differ and closed otherwise. It is served in full when all its requests have been executed. Segments constructed in the 4-chain and 3-chain selection phases are called long segments. A segment from the 4-chain phase may contain more than four requests because Extend may lengthen its seed chain. For a request set $A$, $V(A)$ denotes the vertices incident to its requests.

To compare an optimal schedule with the chain segments selected by BID-FC, split the optimal schedule at each nonzero empty journey. This partitions the served requests into $c^{*}$ consecutive groups, each of which is a directed chain. Each group is a directed chain, maximal only with respect to the consecutive service order in that schedule; no claim is made that it cannot be extended in the request graph. Every group requires one preceding unit-time empty journey, including the first, because no request originates at $o$. Consequently, for $T\ge2$, the following bounds hold (and also hold when the optimum serves no requests, with $c^*=0$):
\nopagebreak[4]

\begin{equation}
\begin{gathered}
m^{*}+c^{*}\le T, \\
m^{*}\le T-1.
\end{gathered}
\label{eq:time}
\end{equation}

A chain of $k$ requests takes at most $k+1$ time units, including its initial empty drive. BID-FC therefore begins with longer chains: completing the 4-chain and then 3-chain phases also leaves residual graphs with no chains of these lengths, enabling progressively sharper bounds on OPT. The choice of length four is justified by the $4/5$ analysis below. In the 4-chain and 3-chain phases, the source-priority rule chooses a seed chain starting at a vertex with no incoming request in the current planning graph, whenever such a seed exists. For complete determinism, ties among eligible requests, chains, cycles, and incident edges may be broken by a fixed lexicographic order on request identities. The approximation analysis applies to every permitted choice, not just this convention. In particular, the endpoint conditions used later arise from the termination of Extend (Observation~\ref{obs:1}), rather than from the source-priority preference.

Algorithm~\ref{alg:3} makes this separation explicit: Steps~1--18 build the plan $\mathcal{L}$ using the mutable request set $S_p$, and Steps~19--28 execute its segments. Thus deleting a request from $S_p$ in Step~9 or 16 does not yet serve it. During execution, $t$ is the remaining integer time budget and $m_{tr}$ is the number of requests taken from the current segment. When writing $r_{xy}$ below, we mean an individual request directed from $x$ to $y$, not necessarily the unique request with these endpoints; request identities distinguish parallel copies in Section~\ref{sec:origin-extension}.

\begin{algorithm}[!htbp]
\caption{BIDIRECTIONAL-FOURCHAIN}\label{alg:3}
\small
\noindent\textbf{Input:} Request set $S$, time limit $T$, and origin $o$; no request originates at $o$\par
\noindent\textbf{Output:} Ordered sequence $\mathrm{ALG}$ of served requests\par\smallskip
\AlgorithmLine{1}{0}{$S_p$ \(\leftarrow\) $S$; $\mathcal{L}$ \(\leftarrow\) empty sequence}{\(\triangleright\) Construct the plan in a copy}
\AlgorithmLine{2}{0}{\textbf{for} $k$ \(\leftarrow\) 4, 3 do}{\(\triangleright\) 4-chain phase, then 3-chain phase}
\AlgorithmLine{3}{1}{\textbf{while} $S_p$ contains a $k$-chain do}{}
\AlgorithmLine{4}{2}{\textbf{if} a $k$-chain starts at a vertex of in-degree 0 then}{}
\AlgorithmLine{5}{3}{$C$ \(\leftarrow\) any such $k$-chain}{\(\triangleright\) Prefer an initial vertex of in-degree zero}
\AlgorithmLine{6}{2}{\textbf{else}}{}
\AlgorithmLine{7}{3}{$C$ \(\leftarrow\) any $k$-chain in $S_p$}{}
\AlgorithmLine{8}{2}{\textbf{end if}}{}
\AlgorithmLine{9}{2}{Delete $E(C)$ from $S_p$}{\(\triangleright\) Assign requests to the plan only}
\AlgorithmLine{10}{2}{($C$, $S_p$) \(\leftarrow\) Extend($C$, $S_p$)}{\(\triangleright\) Call subroutine~\ref{alg:4} (Extend) below to extend $C$ and splice short cycles}
\AlgorithmLine{11}{2}{Append $C$ to $\mathcal{L}$}{}
\AlgorithmLine{12}{1}{\textbf{end while}}{}
\AlgorithmLine{13}{0}{\textbf{end for}}{}
\AlgorithmLine{14}{0}{\textbf{while} $S_p$ contains a 2-chain do}{\(\triangleright\) Including 2-cycles}
\AlgorithmLine{15}{1}{$C$ \(\leftarrow\) any 2-chain in $S_p$}{}
\AlgorithmLine{16}{1}{Delete $E(C)$ from $S_p$; append $C$ to $\mathcal{L}$}{}
\AlgorithmLine{17}{0}{\textbf{end while}}{}
\AlgorithmLine{18}{0}{Append each remaining request in $S_p$ to $\mathcal{L}$ as a singleton segment}{}
\AlgorithmLine{19}{0}{$t\leftarrow\lfloor T\rfloor$; $\mathrm{ALG}$ \(\leftarrow\) empty sequence}{\(\triangleright\) Begin actual execution}
\AlgorithmLine{20}{0}{\textbf{for} $C$ in $\mathcal{L}$ do}{}
\AlgorithmLine{21}{1}{\textbf{if} $t$ \(\le\) 1 then break}{}
\AlgorithmLine{22}{1}{$m_{tr}\leftarrow\min\{|C|,t-1\}$}{\(\triangleright\) Reserve one unit for an empty drive}
\AlgorithmLine{23}{1}{Make an empty drive to $\operatorname{start}(C)$}{}
\AlgorithmLine{24}{1}{$t$ \(\leftarrow\) $t$ \( - \) 1}{}
\AlgorithmLine{25}{1}{Serve the first $m_{tr}$ requests of $C$ and append them to $\mathrm{ALG}$}{}
\AlgorithmLine{26}{1}{$t$ \(\leftarrow\) $t$ \( - \) $m_{tr}$}{}
\AlgorithmLine{27}{0}{\textbf{end for}}{}
\AlgorithmLine{28}{0}{\textbf{return} $\mathrm{ALG}$}{}
\end{algorithm}

If execution serves only a proper prefix of a segment, the remaining budget is zero or one unit; one unit is insufficient for the empty journey and the next request service. Observation~\ref{obs:4} will show that each transition between planned segments indeed requires an empty journey. The purpose of Extend is also structural: besides collecting requests, its cycle splices and rotations prevent short residual cycles from meeting a completed long segment, a property used in the approximation proof.

\begin{algorithm}[!htbp]

\caption{Extend (subroutine)}\label{alg:4}
\small
\noindent\textbf{Input:} Planned segment $C$ with its requests removed from the remaining planning graph $S_p$\par
\noindent\textbf{Output:} Extended segment $C$ and updated planning graph $S_p$\par\smallskip
\AlgorithmLine{1}{0}{\textbf{while} true do}{}
\AlgorithmLine{2}{1}{\textbf{if} $S_p$ contains a request $r=r_{x\,\operatorname{start}(C)}$ then}{\(\triangleright\) Backward extension}
\AlgorithmLine{3}{2}{Prepend $r$ to $C$; delete $r$ from $S_p$}{}
\AlgorithmLine{4}{1}{\textbf{else if} $S_p$ contains a request $r=r_{\operatorname{end}(C)\,y}$ then}{\(\triangleright\) Forward extension}
\AlgorithmLine{5}{2}{Append $r$ to $C$; delete $r$ from $S_p$}{}
\AlgorithmLine{6}{1}{\textbf{else if} $S_p$ contains a 2-cycle or 3-cycle $C_c$ intersecting $V(C)$ then}{}
\AlgorithmLine{7}{2}{Splice $C_c$ into $C$ at a shared vertex}{\(\triangleright\) Return to the same shared vertex}
\AlgorithmLine{8}{2}{Delete $E(C_c)$ from $S_p$}{}
\AlgorithmLine{9}{1}{\textbf{else if} $C$ is closed and a vertex in $V(C)$ is incident to a request in $S_p$ then}{}
\AlgorithmLine{10}{2}{Choose such a vertex $x$ and an incident request $r$}{}
\AlgorithmLine{11}{2}{Rotate $C$ so that it starts and ends at $x$}{}
\AlgorithmLine{12}{2}{\textbf{if} $r$ has its source at $x$ then}{}
\AlgorithmLine{13}{3}{Append $r$ to $C$}{}
\AlgorithmLine{14}{2}{\textbf{else}}{}
\AlgorithmLine{15}{3}{Prepend $r$ to $C$}{\(\triangleright\) Here $r$ has its destination at $x$}
\AlgorithmLine{16}{2}{\textbf{end if}}{}
\AlgorithmLine{17}{2}{Delete $r$ from $S_p$}{}
\AlgorithmLine{18}{1}{\textbf{else}}{}
\AlgorithmLine{19}{2}{\textbf{break}}{\(\triangleright\) No extension condition applies}
\AlgorithmLine{20}{1}{\textbf{end if}}{}
\AlgorithmLine{21}{0}{\textbf{end while}}{}
\AlgorithmLine{22}{0}{\textbf{return} ($C$, $S_p$)}{}
\end{algorithm}

Rotating a closed segment changes only its starting position in the cyclic order of requests. The operation preserves the request set and introduces no repeated request. After an extension or a cycle splice, including an extension following a rotation, the subroutine checks its conditions again in the stated order. Vertices introduced by a spliced cycle are included in these subsequent checks.

\begin{figure}[H]\centering
\resizebox{0.78\linewidth}{!}{%
\begin{tikzpicture}[x=.88cm,y=.88cm,>=stealth,line width=.55pt,every node/.style={font=\small},v/.style={circle,draw,fill=white,inner sep=1.5pt,minimum size=5.2mm},lab/.style={fill=white,inner sep=1pt}]
\node[v] (A) at (0,5) {$A$};
\node[v] (B) at (2,5) {$B$};
\node[v] (C) at (4,5) {$C$};
\node[v] (D) at (6,5) {$D$};
\node[v] (E) at (6,3) {$E$};
\node[v] (F) at (8,5) {$F$};
\node[v] (G) at (10,5) {$G$};
\node[v] (o) at (10,3) {$o$};
\node[v] (H) at (0,1.4) {$H$};
\node[v] (I) at (1.8,1.4) {$I$};
\node[v] (J) at (3.6,1.4) {$J$};
\node[v] (K) at (5.4,1.4) {$K$};
\node[v] (L) at (7,1.4) {$L$};
\node[v] (M) at (8.6,1.4) {$M$};
\node[v] (N) at (10.2,1.4) {$N$};
\node[v] (O) at (0.1,-0.6) {$O$};
\node[v] (P) at (2.1,-0.6) {$P$};
\node[v] (Q) at (4.1,-0.6) {$Q$};
\node[v] (R) at (6.1,-0.6) {$R$};
\node[v] (S) at (8.1,-0.6) {$S$};
\node[v] (T) at (10.1,-0.6) {$T$};
\draw[->] (A) -- node[lab,above] {$r_{AB}$} (B);
\draw[->] (B) -- node[lab,above] {$r_{BC}$} (C);
\draw[->] (C) -- node[lab,above] {$r_{CD}$} (D);
\draw[->] (D) -- node[lab,right] {$r_{DE}$} (E);
\draw[->] (E.west) -- (0,3) -- (A.south);
\node[lab] at (3,3.25) {$r_{EA}$};
\draw[->] (D) -- node[lab,above] {$r_{DF}$} (F);
\draw[->] (F) -- node[lab,above] {$r_{FG}$} (G);
\draw[->] (H) -- node[lab,above] {$r_{HI}$} (I);
\draw[->] (I) -- node[lab,above] {$r_{IJ}$} (J);
\draw[->] (J) -- node[lab,above] {$r_{JK}$} (K);
\draw[->] (L) -- node[lab,above] {$r_{LM}$} (M);
\draw[->] (M) -- node[lab,above] {$r_{MN}$} (N);
\draw[->] (O) -- node[lab,above] {$r_{OP}$} (P);
\draw[->] (Q) -- node[lab,above] {$r_{QR}$} (R);
\draw[->] (S) -- node[lab,above] {$r_{ST}$} (T);
\end{tikzpicture}

}
\caption{A 15-request simple directed graph for BID-FC. Each arrow represents the request indexed by its source and destination; $o$ is the server origin.}\label{fig:5}
\end{figure}
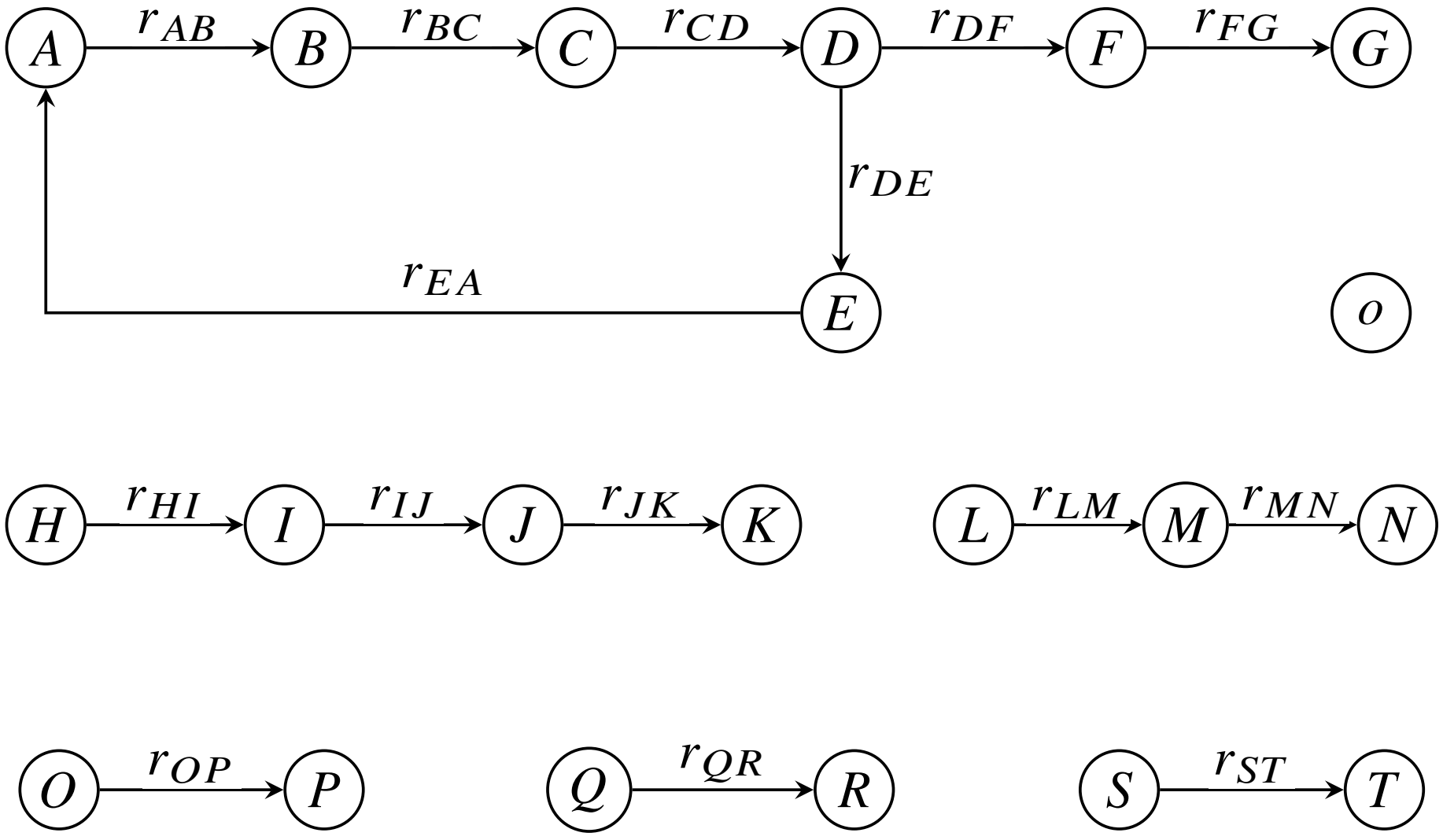

Consider the 15-request instance in Fig.~\ref{fig:5} with time limit $T=20$. The request graph has no parallel arcs. The twenty labeled locations $A,\ldots,T$ are pairwise distinct, and the origin $o$ is a different location. Each request has revenue one, and travel between distinct locations takes one time unit. The drawing specifies the request directions; geometric lengths are irrelevant. We describe one sequence of choices allowed by BID-FC.

The requests $r_{AB},r_{BC},r_{CD},r_{DE},r_{EA}$ form $A\to B\to C\to D\to E\to A$, and $r_{DF},r_{FG}$ form $D\to F\to G$. The remaining requests form the 3-chain $H\to I\to J\to K$, the 2-chain $L\to M\to N$, and three isolated single-request components $O\to P$, $Q\to R$, and $S\to T$.

Initially, the vertices with in-degree zero and positive out-degree are $H,L,O,Q,S$; the longest chains starting at these vertices have lengths three, two, one, one, and one. Thus no 4-chain starts at a vertex of in-degree zero. The algorithm may choose the seed $C=(r_{AB},r_{BC},r_{CD},r_{DE})$, namely $A\to B\to C\to D\to E$, remove these requests from $S_p$, and call subroutine~\ref{alg:4}.

The request $r_{EA}$ enters the initial vertex of the seed. Backward extension therefore produces the closed segment $E\to A\to B\to C\to D\to E$. No residual request enters or leaves $E$, and no residual 2-cycle or 3-cycle intersects this segment. However, $r_{DF}$ leaves the internal vertex $D$. The rotation branch makes $D$ the starting and ending vertex of the closed segment and then appends $r_{DF}$, producing $D\to E\to A\to B\to C\to D\to F$.

In the next iteration, no residual request enters $D$, and forward extension appends $r_{FG}$. No further operation applies, so the seven-request segment is
\nopagebreak[4]

\[
C_1=(r_{DE},r_{EA},r_{AB},r_{BC},r_{CD},r_{DF},r_{FG}).
\]

After deleting $C_1$, no 4-chain remains. The next phases select $C_2=(r_{HI},r_{IJ},r_{JK})$ and $C_3=(r_{LM},r_{MN})$; Extend leaves $C_2$ unchanged. The three remaining requests form singleton segments, ordered here as $(r_{OP})$, $(r_{QR})$, and $(r_{ST})$. Thus the planned segment lengths are $7,3,2,1,1,1$.

Planning consumes no service time. During execution, the initial empty drive $o\to D$ occupies $[0,1]$, and service of $C_1$ occupies $[1,8]$. The server drives empty from $G$ to $H$ during $[8,9]$ and serves $C_2$ during $[9,12]$. It then drives empty from $K$ to $L$ during $[12,13]$ and serves $C_3$ during $[13,15]$. Twelve requests have now been completed.

Next, the empty drive $N\to O$ occupies $[15,16]$, and $r_{OP}$ is served during $[16,17]$. The empty drive $P\to Q$ occupies $[17,18]$, and $r_{QR}$ is served during $[18,19]$. At time 19 the server is at $R$, with only one time unit left. Serving $r_{ST}$ would require both an empty drive to $S$ and a service drive, so execution stops. The schedule serves $m=14$ requests using fourteen service drives and five empty drives. This run illustrates backward extension, rotation of a closed segment to a new starting vertex, and forward extension.

We first establish the running time before analyzing the approximation guarantee.
\nopagebreak[4]

\ClaimSpace
\begin{papertheorem}\label{thm:5}

BID-FC can be implemented using $O(|V|+|S|^5)$ elementary operations and runs in time polynomial in the input encoding length.

\end{papertheorem}
\nopagebreak[4]

\begin{proof}

There are $O(|S|^4)$ ordered quadruples of distinct requests. Checking whether any one forms a 4-chain uses constant-time endpoint comparisons, after a suitable representation of the requests; therefore a 4-chain seed can be found, or its absence certified, in $O(|S|^4)$ operations. At most $|S|$ seeds are chosen because each choice removes at least one request. This accounts for $O(|S|^5)$ operations in the 4-chain phase; searches for 3- and 2-chain seeds are no more expensive.

Each iteration of Extend either removes at least one previously unselected request or terminates. Since the plan contains request-disjoint segments, there are at most $|S|$ successful extensions and short-cycle splices over the entire run. A 2- or 3-cycle can be found by enumerating at most $O(|S|^3)$ request tuples; tests for an incident request, rotations, and splices can also be carried out by scanning the current segment and request set. These operations fit within the $O(|S|^5)$ bound. Reading $V$ adds $O(|V|)$ work.

During execution, the algorithm performs one iteration per planned segment and only basic arithmetic on $\lfloor T\rfloor$. It does not iterate $T$ times. Thus the operation count is $O(|V|+|S|^5)$, and the bit complexity is polynomial even when $T$ is encoded in binary. No longest-path subroutine is used: the only searched chains have length at most four.
\end{proof}

\section{Analysis of BID-FC}\label{sec:7}

We prove the $4/5$ guarantee in three steps. First, we establish structural properties of the segments produced using Extend (Observations~\ref{obs:1}--\ref{obs:5}). Second, we bound the optimum using labels on the residual request graph, first after execution has completed all segments constructed in the 4-chain selection phase and then after it has completed those from the 3-chain selection phase (Lemmas~\ref{lem:7}--\ref{lem:12}). Third, we analyze execution of segments constructed in the 2-chain selection phase using binary labels (Lemmas~\ref{lem:13}--\ref{lem:15}). Theorem~\ref{thm:6} combines the bounds according to which group of planned segments the server is executing when it stops. The labels are used only in the proof, not by the algorithm.

We begin with the structural properties of Extend. In particular, its endpoint conditions will control both residual labels and the time required to move between planned segments.
\nopagebreak[4]

\ClaimSpace
\begin{paperobservation}\label{obs:1}

Every segment $C$ returned by Extend is a directed trail of distinct requests. At termination, no request in the remaining planning graph enters its initial vertex or leaves its final vertex. No remaining 2-cycle or 3-cycle shares a vertex with $C$. If $C$ is closed, no remaining request is incident to any vertex of $C$.

\end{paperobservation}
\nopagebreak[4]

\begin{proof}

Initially the seed is a directed trail of distinct requests. Every step of Extend attaches unused requests in an order that preserves continuity: prepending ends at the old start, appending begins at the old end, splicing a cycle returns to its insertion vertex, and rotating a closed trail changes only its starting occurrence. Selected requests are immediately deleted from the remaining planning graph, so none can be selected twice.

When Extend terminates, none of its four tests succeeds. In particular, no remaining edge enters the start or leaves the end, no remaining 2- or 3-cycle meets a vertex of the segment, and, if the segment is closed, no remaining edge is incident to any of its vertices (otherwise the rotation step would apply). These are exactly the asserted properties.
\end{proof}

We will assign different labels to the initial and final vertices of served open segments. The next observation ensures that these assignments are compatible even when different segments share vertices.
\nopagebreak[4]

\ClaimSpace
\begin{paperobservation}\label{obs:2}

Consider the long segments returned by Extend and subsequently served in full. The set of initial vertices of their open segments is disjoint from the set of final vertices of their open segments. In addition, no vertex of a closed segment in this collection is an endpoint of an open segment in the collection.

\end{paperobservation}
\nopagebreak[4]

\begin{proof}

First consider a single open segment: by definition its initial and final vertices differ. Now let $C_i$ and $C_j$ be two distinct completed long segments, with $C_i$ chosen earlier. All edges of $C_j$ were still in the planning graph when Extend finished $C_i$. If $\operatorname{start}(C_i)=\operatorname{end}(C_j)$, the final edge of $C_j$ would enter the initial vertex of $C_i$, contrary to Observation~\ref{obs:1}. Similarly, $\operatorname{end}(C_i)=\operatorname{start}(C_j)$ would give a remaining edge leaving the final vertex of $C_i$. Therefore no initial vertex of an open segment can be a final vertex of another open segment.

If $C_i$ is closed, Observation~\ref{obs:1} says that none of its vertices is incident to a remaining request, so the later segment $C_j$ cannot meet it. If instead $C_j$ is closed and shares a vertex with an endpoint of the earlier open segment $C_i$, then the closed trail has both an incoming and an outgoing edge at that shared vertex. One of these edges contradicts the corresponding endpoint condition for $C_i$ in Observation~\ref{obs:1}. This proves the second assertion.
\end{proof}

After all 4-chains have been removed from the planning graph, the length of a segment selected in the next phase is fixed. This lets us express the contribution of the 3-chain phase directly in terms of its number of completed segments.
\nopagebreak[4]

\ClaimSpace
\begin{paperobservation}\label{obs:3}

Every segment constructed in the 3-chain selection phase contains exactly three requests.

\end{paperobservation}
\nopagebreak[4]

\begin{proof}

At the end of the 4-chain planning phase, there is no 4-chain left in the planning graph; otherwise that phase's selection loop would continue. A 3-chain seed is therefore selected from a graph with no 4-chain. Every operation of Extend keeps the result a directed trail using edges that were present when the seed was chosen. If the resulting segment contained four or more edges, its first four consecutive edges would themselves form a 4-chain in that earlier graph, a contradiction. The segment thus has exactly its three seed requests.
\end{proof}

To convert counts of served requests and segments into elapsed time, we need the exact number of empty drives. The endpoint conditions rule out a zero-time transition between consecutive planned segments.
\nopagebreak[4]

\ClaimSpace
\begin{paperobservation}\label{obs:4}

If at least one segment is planned, exactly one unit-time empty drive is necessary and sufficient to enter the first segment. Exactly one such drive is also necessary and sufficient between the end of one fully served planned segment and the beginning of the next.

\end{paperobservation}
\nopagebreak[4]

\begin{proof}

Because no request starts at the origin $o$, the first planned segment begins at a different location and requires exactly one unit-time empty drive. Consider next a segment $C$ served in full, followed in the plan by a segment $C'$. We show that the end of $C$ differs from the start of $C'$.

If $C$ was constructed in a 4- or 3-chain phase, Observation~\ref{obs:1} says no edge still in the planning graph at the end of its construction leaves $\operatorname{end}(C)$. The first edge of the later segment $C'$ was still present then, so it cannot leave that vertex. If $C$ is a 2-chain selected in the 2-chain phase, an edge leaving its final vertex that belongs to a later segment would extend $C$ to a 3-chain in the graph present when $C$ was chosen; no such chain remained after the 3-chain phase. Finally, if $C$ is a singleton, a later edge leaving its final vertex would form a 2-chain with it, contrary to the exhaustion of the 2-chain phase. Thus each transition requires a drive between distinct locations. In the uniform metric this drive costs exactly one time unit.
\end{proof}

In the execution analysis, a selection phase is considered completed only after every segment constructed in that phase and all preceding phases has been served in full. This is a condition on the \emph{executed prefix of the plan}, not a condition on the mutable graph used earlier in planning. If execution stops partway through a segment, that segment is not counted as completed, and results requiring completion of its phase cannot yet be applied.

Let $C^{(4)}_1,\ldots,C^{(4)}_{c_4}$ be the segments constructed in the 4-chain selection phase that are subsequently served in full. Each was formed by extending a seed chain of four requests, so $|C^{(4)}_i|\ge4$. Define
\nopagebreak[4]

\[
\begin{aligned}
 m_4&=\sum_{i=1}^{c_4}|C^{(4)}_i|,\\
 m_4^{ex}&=\sum_{i=1}^{c_4}\bigl(|C^{(4)}_i|-4\bigr)=m_4-4c_4.
\end{aligned}
\]

Thus the superscript ${ex}$ stands for \emph{extra}, and $m_4^{ex}$ counts exactly the requests added beyond the four-request seeds of these fully served segments; it excludes requests in a truncated segment. By Observation~\ref{obs:3}, each segment constructed in the 3-chain selection phase contains exactly three requests. If $c_3$ of these segments are subsequently served in full, the total number $m_l$ of requests in completed \emph{long} segments and the number $c_l$ of such segments satisfy
\nopagebreak[4]

\[
\begin{gathered}
 m_l=m_4+3c_3=4c_4+3c_3+m_4^{ex},\\
 c_l=c_4+c_3.
\end{gathered}
\]

The label bounds below concern the requests not included in the long segments already served. We use them at two completed-stage boundaries: after all 4-chain segments have been served in full, and after all 3-chain segments have also been served in full. At either stage, let $S_l$ be the set of request arcs in long segments served in full up to that stage, and let $R_l:=S\setminus S_l$ be the remaining request arcs. We also write $R_l$ for the directed graph $(V,R_l)$ when referring to its chains or cycles. Thus $S_l$ excludes requests in a segment that was only partially served; by contrast, $S_p$ denotes the mutable request set used during planning.

Let $\ell_r$ denote an upper bound on the number of arcs in a residual directed chain. After all 4-chain segments have been served, $R_l$ has no 4-chain, so we take $\ell_r=3$. After the 3-chain segments have also been served, it has no 3-chain, so we take $\ell_r=2$. We construct the labels and auxiliary-weight functions separately for these two stages; $S_l$ and $R_l$ always refer to the stage currently under discussion.

The selected requests in an optimal chain divide it into consecutive pieces made only of residual requests. We call these pieces \emph{residual blocks}; they need not be longest chains in $R_l$. If the optimal chain contains requests $\alpha_1,\ldots,\alpha_j$ from $S_l$ in service order, write it as $B_0,\alpha_1,B_1,\ldots,\alpha_j,B_j$. Every $B_i$ consists solely of arcs in $R_l$ and may be empty. We call $B_0$ the \emph{residual prefix}, $B_j$ the \emph{residual suffix}, and each $B_i$ with $1\le i<j$ a \emph{residual connecting block}. The prefix ends at $s_{\alpha_1}$, a connecting block runs from $f_{\alpha_i}$ to $s_{\alpha_{i+1}}$, and the suffix starts at $f_{\alpha_j}$. If there are no requests from $S_l$, the entire chain lies in $R_l$ and has length at most $\ell_r$. Each residual block is a residual chain, but a residual chain is any directed chain in $R_l$, whether or not it appears in an optimal schedule. This distinction matters because Lemma~\ref{lem:7} treats arbitrary residual chains and is then applied to the particular residual blocks of an optimal chain.

To bound a residual block using only its endpoint, we measure how long a residual chain could be before reaching that endpoint. For each $x\in V(S_l)$, let $h_{or}(x)$ be the maximum number of request arcs in a directed chain of $R_l$ ending at $x$; the length-zero chain consisting only of vertex $x$ is permitted. Because every residual chain has at most $\ell_r$ requests,
\nopagebreak[4]

\[
0\le h_{or}(x)\le\ell_r.
\]

To compare labels at the two ends of a residual block, we will join it to a longest residual chain. The next observation rules out a directed cycle through any vertex incident to a completed long segment, ensuring that this concatenation does not repeat a request.
\nopagebreak[4]

\ClaimSpace
\begin{paperobservation}\label{obs:5}

No directed cycle in $R_l$ passes through a vertex in $V(S_l)$.

\end{paperobservation}
\nopagebreak[4]

\begin{proof}

Consider the residual graph at either of the two stages. Once the 4-chain phase is complete, no residual 4-chain exists, so any simple directed residual cycle has at most three edges. Once the 3-chain phase is also complete, no residual 3-chain exists, so any such cycle has at most two edges. (The uniform-case restrictions exclude self-loops.)

Suppose that a residual cycle $Q$ meets a long segment $C$ completed before the stage under consideration. Every edge of $Q$ lies in $R_l=S\setminus S_l$, so none was selected into any completed long segment. In particular, all the edges of $Q$ were still in the planning graph when Extend finished constructing $C$, because planning removes requests but never creates them. Thus a remaining 2- or 3-cycle shared a vertex with $C$ at that moment, contradicting Observation~\ref{obs:1}. No residual cycle can therefore meet $V(S_l)$.
\end{proof}

The following lemma proves three bounds for \emph{any} residual chain with the indicated endpoints. Applying them to the prefix, connecting blocks, and suffix of an optimal chain will require no further assumption about which optimal chain contains the block.
\nopagebreak[4]

\ClaimSpace
\begin{paperlemma}\label{lem:7}

Let $B$ be a directed chain consisting only of request arcs in $R_l$, and let $|B|$ be its number of arcs. Then (a) if $B$ ends at $x\in V(S_l)$, $|B|\le h_{or}(x)$; (b) if $B$ starts at $x\in V(S_l)$ and ends at $y\in V(S_l)$, $|B|\le h_{or}(y)-h_{or}(x)$; and (c) if $B$ starts at $x\in V(S_l)$, $|B|\le\ell_r-h_{or}(x)$. In particular, they apply to the residual prefix, connecting blocks, and suffix of the optimal-chain decomposition defined above, whenever the corresponding endpoints belong to $V(S_l)$.

\end{paperlemma}
\nopagebreak[4]

\begin{proof}
We prove each bound for an arbitrary residual chain $B$ satisfying the stated
endpoint conditions. For part~(a), if $B$ ends at $x$, then the definition of
$h_{or}(x)$ immediately gives
\begin{equation}
 |B|\le h_{or}(x).
\label{eq:prefix0}
\end{equation}

For parts~(b) and~(c), fix a vertex $x\in V(S_l)$ and choose a residual chain
$P$ ending at $x$ with $|P|=h_{or}(x)$. We claim that $P$ can be followed by
\emph{any} residual chain $B$ starting at $x$, without repeating a request.
Indeed, Observation~\ref{obs:5} implies that neither $P$ nor $B$ visits $x$
more than once: two visits would give a directed closed walk through $x$.
If $P$ and $B$ shared another vertex $z\ne x$, the portion of $B$ from $x$
to $z$, followed by the portion of $P$ from $z$ to $x$, would be a directed
closed walk through $x$. Deleting repeated intermediate subwalks would yield
a directed cycle through $x$, contradicting Observation~\ref{obs:5}.
Thus their only common vertex is $x$, and their concatenation $PB$ is a
residual chain of length $h_{or}(x)+|B|$. This also covers an empty $P$ or
$B$, by interpreting an empty chain as the length-zero chain at its endpoint.

For part~(b), suppose additionally that $B$ ends at $y\in V(S_l)$.
Then $PB$ is a residual chain ending at $y$, so
\begin{equation}
 h_{or}(x)+|B|=|PB|\le h_{or}(y),
 \qquad\text{and hence}\qquad
 |B|\le h_{or}(y)-h_{or}(x).
\label{eq:block0}
\end{equation}
For part~(c), regardless of the last vertex of $B$, the chain $PB$ has
at most $\ell_r$ requests by the definition of $\ell_r$. Therefore
\begin{equation}
 h_{or}(x)+|B|=|PB|\le\ell_r,
 \qquad\text{and hence}\qquad
 |B|\le\ell_r-h_{or}(x).
\label{eq:suffix0}
\end{equation}
All three assertions follow.
\end{proof}

We will soon assign an \emph{auxiliary weight} to each request in a completed long segment. This is an accounting quantity used only in the proof; every actual request still has unit revenue. To bound the total auxiliary weight of an open segment, it will be convenient for its initial vertex to have label $0$ and its final vertex to have label $\ell_r$. Observation~\ref{obs:1} implies that no residual request enters the initial vertex, so its original label $h_{or}$ is already $0$. The final vertex, however, may have original label smaller than $\ell_r$. We therefore raise the labels at the final vertices of completed open segments to $\ell_r$. This change is useful only if the residual-chain inequalities just proved remain valid after relabeling; that is the purpose of the next lemma.

Let $V_e$ be the set of final vertices of open long segments served in full up to the stage under consideration. For every $x\in V(S_l)$, define the \emph{adjusted label}
\[
h(x)=\begin{cases}\ell_r,&x\in V_e,\\ h_{or}(x),&x\notin V_e.\end{cases}
\]
In the 4-chain analysis we use $\ell_r=3$; after completion of the 3-chain phase we recompute the labels with $\ell_r=2$.

After this adjustment, $h(x)$ need not be a longest-chain length. We will use it only if the endpoint inequalities of Lemma~\ref{lem:7} still hold, and if completed segments have the intended endpoint labels.
\nopagebreak[4]

\ClaimSpace
\begin{paperlemma}\label{lem:8}

For every residual chain $B$ with the endpoint conditions in parts (a)--(c) of Lemma~\ref{lem:7}, the corresponding inequalities remain true when $h_{or}$ is replaced by $h$. Among the long segments served in full up to the stage under consideration, every open segment has initial label zero and final label $\ell_r$, and every vertex of a closed segment has label zero.

\end{paperlemma}
\nopagebreak[4]

\begin{proof}

The adjustment only increases labels, so $0\le h_{or}(x)\le h(x)\le\ell_r$. We first establish the endpoint values stated in the lemma. No residual request enters the initial vertex of a completed open long segment (Observation~\ref{obs:1}). Therefore the longest residual chain ending there has length zero. By Observation~\ref{obs:2}, that initial vertex is not a final vertex of an open long segment, so its adjusted label stays zero. Every final vertex of an open long segment receives label $\ell_r$ by definition. A vertex belonging to a completed closed segment has no incident residual request (Observation~\ref{obs:1}) and is not relabeled as an open-segment final vertex (Observation~\ref{obs:2}), so it has label zero.

We next verify that the three inequalities survive the adjustment.

\emph{Chains ending at a selected vertex:} Raising the label at the endpoint of a residual chain can only relax its upper bound:
\begin{equation}
 |B|\le h_{or}(x)\le h(x).
\label{eq:prefix}
\end{equation}

\emph{Chains between selected vertices:} If a nonempty residual chain starts at $x\in V(S_l)$ and ends at $y\in V(S_l)$, then $x\notin V_e$, since no residual request leaves a final vertex of a completed open long segment. Consequently $h(x)=h_{or}(x)$, whereas $h(y)\ge h_{or}(y)$. Lemma~\ref{lem:7} gives
\begin{equation}
 |B|\le h_{or}(y)-h_{or}(x)\le h(y)-h(x).
\label{eq:block}
\end{equation}
If the chain is empty, $x=y$ and both sides are zero. This check matters: increasing the labels at \emph{both} ends arbitrarily would not necessarily preserve their difference.

\emph{Chains starting at a selected vertex:} If $x\notin V_e$, no label changes and Lemma~\ref{lem:7} applies. If $x\in V_e$, there is no residual outgoing request from $x$, so the only such chain is empty; its bound becomes $0\le\ell_r-h(x)=0$. In either case
\begin{equation}
 |B|\le\ell_r-h(x).
\label{eq:suffix}
\end{equation}
All three inequalities and the claimed endpoint labels hold.
\end{proof}

The endpoint labels now have the values needed to bound completed segments. Since changing a label can change the auxiliary weight assigned to an incident request, we will work directly with the adjusted labels, without comparing the weights before and after relabeling.

The residual-block bounds involve differences of vertex labels. When we add these bounds along an optimal chain, the intermediate label terms cancel. To exploit this cancellation, we assign each selected request $r=r_{xy}\in S_l$ the following \emph{auxiliary weight}, and define its total over $S_l$:
\[
\boxed{\omega(r_{xy})=\max\{1+h(x)-h(y),0\}},\qquad
\boxed{\Omega=\sum_{r\in S_l}\omega(r)}.
\]
These quantities are not revenues or travel times: they are used only to upper-bound the optimum. The maximum with zero ensures that all auxiliary weights are nonnegative, so the sum over selected requests used by OPT is at most $\Omega$. For any completed long segment $C$, we also write
\[
\boxed{\Omega(C)=\sum_{r\in E(C)}\omega(r)}
\]
for its \emph{total auxiliary weight}. As the completed long segments partition $S_l$, their total auxiliary weights sum to $\Omega$.

Decomposing an optimal chain at the requests in $S_l$ makes the intervening label differences telescope. This gives an upper bound on the optimum in terms of $\Omega$.
\nopagebreak[4]

\ClaimSpace
\begin{paperlemma}\label{lem:9}

Every optimal chain $C^{*}$ satisfies $|C^{*}|\le\ell_r+\sum_{r\in E(C^{*})\cap S_l}\omega(r)$. Consequently, $m^{*}\le\ell_r c^{*}+\Omega$.

\end{paperlemma}
\nopagebreak[4]

\begin{proof}

Fix one maximal chain $C^*$ in an optimal schedule. If all of its requests lie in $R_l$, then $|C^*|\le\ell_r$ and the claim is immediate. Otherwise, list its requests belonging to $S_l$ as $\alpha_i=r_{x_i y_i}$ for $i=1,\ldots,j$, in their order of service. The intervening sequences of residual requests form blocks $B_0,B_1,\ldots,B_j$:
\[
 C^*=B_0,\alpha_1,B_1,\ldots,\alpha_j,B_j.
\]
The first block ends at $x_1$; block $B_i$ for $1\le i<j$ runs from $y_i$ to $x_{i+1}$; and the last starts at $y_j$. Empty blocks are allowed. Applying the three inequalities of Lemma~\ref{lem:8}, respectively, bounds their lengths by
\[
 |B_0|\le h(x_1),\quad
 |B_i|\le h(x_{i+1})-h(y_i),\quad
 |B_j|\le\ell_r-h(y_j).
\]
The chain contains exactly $j$ selected requests, so adding these inequalities yields
\begin{align*}
 |C^*|
 &\le j+h(x_1)+\sum_{i=1}^{j-1}\bigl(h(x_{i+1})-h(y_i)\bigr)+\ell_r-h(y_j)\\
 &=\ell_r+\sum_{i=1}^{j}\bigl(1+h(x_i)-h(y_i)\bigr)\\
 &\le\ell_r+\sum_{i=1}^j\omega(\alpha_i).
\end{align*}
The middle equality is the purpose of the labels: all terms from the residual blocks telescope, leaving only a constant $\ell_r$ and one contribution per request in $S_l$. Thus
\begin{equation}
 |C^*|\le\ell_r+\sum_{r\in E(C^*)\cap S_l}\omega(r).
\label{eq:chainweight}
\end{equation}
Summing over the $c^*$ maximal chains of the optimal schedule counts each optimal request once. Since $\omega(r)\ge0$, the sum of auxiliary weights of requests in $S_l$ used by those chains is at most the total auxiliary weight $\Omega$ of all requests in $S_l$. Therefore
\begin{equation}
 m^*\le\ell_r c^*+\Omega.
\label{eq:optimalweight}
\end{equation}
The term $\ell_r$ is a bound on the residual contribution \emph{per optimal chain}, not a bound on the length of the entire optimal chain.
\end{proof}

The auxiliary-weight function $\omega$ is defined only on $S_l$. Thus \eqref{eq:chainweight} sums $\omega(r)$ only over requests that lie both in the optimal chain and in $S_l$; residual requests are accounted for by the $\ell_r$ term, not assigned a weight here.

We have bounded $m^*$ using $\Omega$. Since completed long segments partition $S_l$, we now bound each segment's auxiliary weight $\Omega(C)$ separately. For an open segment, write its vertex sequence as $C=(v_0,v_1,\ldots,v_\ell)$, where $\ell=|C|$, and abbreviate $h_i=h(v_i)$. By Lemma~\ref{lem:8}, the adjusted labels satisfy
\nopagebreak[4]

\[
\begin{gathered}
h_0=0, \\
h_{\ell}=\ell_r, \\
0\le h_i\le \ell_r.
\end{gathered}
\]

The total auxiliary weight to be bounded is
\nopagebreak[4]

\[
\Omega(C)=\sum_{i=1}^{\ell}\max\{1+h_{i-1}-h_i,0\}.
\]

The next lemma proves an upper bound on $\Omega(C)$ using only these numerical conditions on the labels. We first show that it suffices to consider labels $0$ and $\ell_r$, and then count the contributions of successive pairs of labels. The argument applies even if $C$ visits the same graph vertex more than once.
\nopagebreak[4]

\ClaimSpace
\begin{paperlemma}\label{lem:10}

For an open long segment $C$ served in full up to the stage under consideration and containing $\ell$ requests, $\Omega(C)\le\ell-1+(\ell_r-1)\lfloor(\ell-1)/2\rfloor$.

\end{paperlemma}
\nopagebreak[4]

\begin{proof}
Write the successive vertex labels of $C$ as $h_0,\ldots,h_\ell$. Lemma~\ref{lem:8} gives $h_0=0$, $h_\ell=\ell_r$, and $0\le h_i\le\ell_r$. We prove the required upper bound for \emph{every} numerical sequence satisfying these conditions; the actual labels on $C$ form one such sequence.

Fix all labels except an internal label $h_i=h$. The contribution of the two adjacent requests to the auxiliary-weight sum is
\[
 F(h)=\max\{1+h_{i-1}-h,0\}
      +\max\{1+h-h_{i+1},0\}.
\]
Each summand is the maximum of two affine functions of $h$, so both summands and their sum $F$ are convex. Therefore, for $0\le h\le\ell_r$,
\[
 F(h)\le
 \left(1-\frac{h}{\ell_r}\right)F(0)
 +\frac{h}{\ell_r}F(\ell_r)
 \le\max\{F(0),F(\ell_r)\}.
\]
Replacing $h_i$ by $0$ or $\ell_r$ can thus only increase (or preserve) the sum. Repeating this step for the internal positions shows that it suffices to bound sequences whose labels all lie in $\{0,\ell_r\}$.

In such a sequence, the $i$th request contributes $\max\{1+h_{i-1}-h_i,0\}$ to the sum. There are four possibilities:
\[
\begin{array}{c|cccc}
(h_{i-1},h_i)&(0,0)&(0,\ell_r)&(\ell_r,0)&(\ell_r,\ell_r)\\ \hline
\text{contribution}&1&0&\ell_r+1&1
\end{array}
\]
Let $u$ be the number of consecutive pairs $(0,\ell_r)$ and $d$ the number $(\ell_r,0)$. Since the sequence starts at $0$ and ends at $\ell_r$, we have $u=d+1$. The remaining $\ell-u-d=\ell-2d-1$ pairs have equal labels. Consequently, the sum for this extremal-label sequence equals
\[
 0\cdot u+(\ell_r+1)d+(\ell-2d-1)
 =\ell-1+(\ell_r-1)d.
\]
Since $u+d=2d+1\le\ell$, we have $d\le\lfloor(\ell-1)/2\rfloor$. The extremal-label sequence has auxiliary-weight sum at least $\Omega(C)$, so
\begin{equation}
 \Omega(C)\le\ell-1+(\ell_r-1)\left\lfloor\frac{\ell-1}{2}\right\rfloor.
\label{eq:openweight}
\end{equation}
This proves the lemma. 
\end{proof}

By Observation~\ref{obs:1}, every vertex of a closed segment is isolated in the residual graph; by Lemma~\ref{lem:8}, its adjusted label is zero. Hence every request in the segment has auxiliary weight $\omega(r)=1$, and $\Omega(C)=|C|$. The required isolation is in the residual graph, not in the input request graph; Observation~\ref{obs:2} also ensures that these vertices are outside the set of final vertices relabeled for open segments.

Suppose execution has completed every segment constructed in the 4-chain selection phase. The remaining request graph $R_l$ has no directed chain of four requests, so its chains have at most three arcs ($\ell_r=3$). Lemma~\ref{lem:10} bounds $\Omega(C)$ for each completed open 4-chain segment $C$; for a completed closed segment, $\Omega(C)=|C|$. Summing these bounds over all $c_4$ completed segments gives an upper bound on $\Omega$. Combining it with Lemma~\ref{lem:9} and the time bound \eqref{eq:time} yields the next inequality for $m^*$.
\nopagebreak[4]

\ClaimSpace
\begin{paperlemma}\label{lem:11}

Suppose the 4-chain phase has been completed. Let its $c_4$ segments contain $m_4=4c_4+m_{4}^{ex}$ requests in total, where $m_{4}^{ex}\ge0$. Then
\nopagebreak[4]

\begin{equation}
4m^{*}\le3T+3m_4-7c_4.
\label{eq:B4}
\end{equation}

\end{paperlemma}
\nopagebreak[4]

\begin{proof}

We apply the label construction with $\ell_r=3$. It is enough to show that the total auxiliary weight of each completed 4-phase segment of length $\ell\ge4$ is at most $3\ell-7$.

For an open segment with $\ell=4$, Lemma~\ref{lem:10} gives $\Omega(C)\le4-1+2\lfloor3/2\rfloor=5=3\ell-7$. For $\ell\ge5$, the same lemma gives
\[
 \Omega(C)\le\ell-1+2\left\lfloor\frac{\ell-1}{2}\right\rfloor
 \le2\ell-2\le3\ell-7.
\]
For a closed segment, Lemma~\ref{lem:8} assigns zero to every vertex label, and therefore $\Omega(C)=\ell\le3\ell-7$ for $\ell\ge4$. Summing over the $c_4$ completed 4-phase segments yields $\Omega\le3m_4-7c_4$.

Lemma~\ref{lem:9} now gives $m^*\le3c^*+3m_4-7c_4$. Since the optimal schedule uses at least one empty drive per maximal chain, its time bound~\eqref{eq:time} implies $c^*\le T-m^*$. Substitution gives
\[
 m^*\le3(T-m^*)+3m_4-7c_4,
\]
and rearrangement yields~\eqref{eq:B4}.
\end{proof}

If the 3-chain phase also finishes, the residual path length drops to at most two. Applying the same argument with residual-chain bound $\ell_r=2$ gives an inequality accounting for all completed long segments. This is the bound needed for the analysis of an incomplete 2-chain phase.
\nopagebreak[4]

\ClaimSpace
\begin{paperlemma}\label{lem:12}

Suppose the 3-chain phase has also been completed, serving $c_3$ 3-chains after the 4-chain phase. With $m_l=m_4+3c_3$ and $c_l=c_4+c_3$, we have
\nopagebreak[4]

\begin{equation}
3m^{*}\le2T+\frac{3}{2}(m_l-c_l).
\label{eq:B3}
\end{equation}

\end{paperlemma}
\nopagebreak[4]

\begin{proof}

Use a new labeling for the residual graph after the 3-chain phase, now with $\ell_r=2$. Each completed open long segment has length $\ell\ge3$, so Lemma~\ref{lem:10} gives
\[
 \Omega(C)\le\ell-1+\left\lfloor\frac{\ell-1}{2}\right\rfloor
 \le\tfrac32(\ell-1).
\]
For a completed closed long segment, Lemma~\ref{lem:8} gives $\Omega(C)=\ell$, which is at most $\tfrac32(\ell-1)$ because $\ell\ge3$. Summing over the $c_l$ completed long segments therefore yields $\Omega\le\tfrac32(m_l-c_l)$.

By Lemma~\ref{lem:9}, $m^*\le2c^*+\Omega$. Combine this with $c^*\le T-m^*$ from~\eqref{eq:time} to obtain
\[
 m^*\le2(T-m^*)+\tfrac32(m_l-c_l).
\]
Rearranging proves~\eqref{eq:B3}. The use of a \emph{new} labeling is essential: the residual graph and the allowed label range have changed since Lemma~\ref{lem:11}.
\end{proof}

After the 3-chain phase, the residual graph $R_l$ has no 3-chain. Any directed cycle must therefore have exactly two edges, and any additional residual request incident to its vertices would extend the cycle (in a suitable starting order) to a 3-chain. Thus every residual 2-cycle forms an isolated component of $R_l$. Removing these components leaves an acyclic graph $R_l^{ac}$ in which every directed chain has length at most two. This separation is useful because a 2-cycle contributes differently to the subsequent binary-label count.

By Observation~\ref{obs:5}, these 2-cycles share no vertex with any completed long segment. Hence they are isolated even in the original request graph $S$: all other requests would be either in $R_l$, contradicting residual isolation, or in $S_l$, contradicting Observation~\ref{obs:5}. Consider all 2-chain segments chosen in the 2-chain \emph{planning} phase. Call a chosen 2-chain \emph{ordinary} if its start and end vertices differ; otherwise it is a directed 2-cycle. Let $c_2^{pa}$ be the number of ordinary planned 2-chains ($pa$ for paths), $c_2^{cy}$ the number of planned 2-cycles ($cy$ for cycles), and $c_2^{pl}=c_2^{pa}+c_2^{cy}$ their total number ($pl$ for planned). The cycles are isolated components of $R_l$, so selecting any 2-chain cannot split one of them. Let $R_2$ be the set of residual arcs after \emph{all} planned 2-chains have been removed; it contains no 2-chain. The counts $c_2^{pa}$, $c_2^{cy}$, and $c_2^{pl}$ concern planning, regardless of how many segments are eventually served.

We now change to a \emph{second} auxiliary-weight argument for the 2-chain stage. Our goal is to give every request left in $R_2$ zero auxiliary weight, while making the total auxiliary weight of each extracted ordinary 2-chain equal to one. For this, we define a binary vertex label $h_b$. It is unrelated to the longest-chain labels $h_{or}$ and $h$ used above.

The label is defined for every vertex outside the isolated residual 2-cycles. We call a vertex \emph{internal in $R_l$} if it has at least one incoming and at least one outgoing request arc in $R_l$. The following cases are taken in the displayed order; the last choice of zero merely makes an otherwise arbitrary choice explicit:
\[
\boxed{
 h_b(x)=\begin{cases}
 1, & \text{no request of $R_l$ leaves $x$},\\
 0, & \text{some request of $R_l$ leaves $x$, but none enters $x$},\\
 0, & \text{$x$ is internal in $R_l$ and a request of $R_2$ leaves $x$},\\
 1, & \text{$x$ is internal in $R_l$ and a request of $R_2$ enters $x$},\\
 0, & \text{otherwise}.
 \end{cases}}
\]
These rules are consistent: $R_2$ contains no 2-chain, so no vertex has both an incoming and an outgoing request in $R_2$. Thus the third and fourth cases cannot both apply. In particular, if $r_{xy}\in R_2$, then $h_b(x)=0$ and $h_b(y)=1$.

\begin{figure}[htbp]
\centering
\begin{tikzpicture}[>=stealth,thick,
  every node/.style={font=\small},
  vertex/.style={draw,rounded corners=2pt,minimum width=1.2cm,minimum height=.74cm,fill=black!5}]
 \node[vertex] (x) at (-2.7,0) {$x:0$};
 \node[vertex] (y) at (0,0) {$y:0$};
 \node[vertex] (z) at (2.7,0) {$z:1$};
 \node[vertex] (w) at (0,-1.8) {$w:1$};
 \draw[->,dashed,gray] (x)--node[above,font=\footnotesize]{selected} (y);
 \draw[->,dashed,gray] (y)--node[above,font=\footnotesize]{selected} (z);
 \draw[->,very thick] (y)--node[right,font=\footnotesize]{$R_2$} (w);
\end{tikzpicture}
\caption{An example of the binary labels $h_b$. The dashed requests $x\to y\to z$ form an ordinary 2-chain removed during planning, while the solid request $y\to w$ remains in $R_2$. Thus $h_b(y)=0$ because an outgoing request remains, and $h_b(z)=h_b(w)=1$ because neither vertex has an outgoing request in $R_l$. The remaining request is directed from a vertex labeled $0$ to one labeled $1$, and the selected 2-chain has endpoint labels $0$ and $1$.}
\label{fig:binary-labels}
\end{figure}
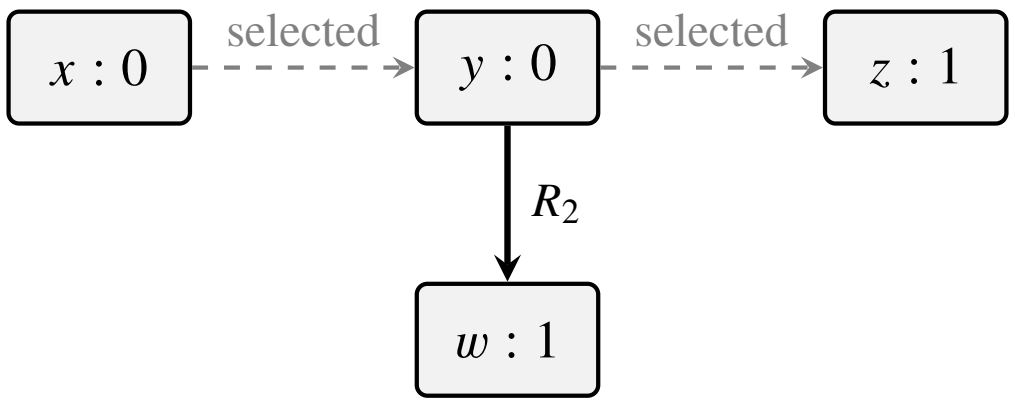

Figure~\ref{fig:binary-labels} illustrates why the labeling is useful. We now introduce the \emph{binary auxiliary weight} $\omega_b$, separate from the earlier $\omega$. Its domain $S_{re}\subseteq S$ consists of all original request arcs except the two arcs of each isolated 2-cycle of $R_l$. For every $r_{xy}\in S_{re}$, define
\nopagebreak[4]

\[
\begin{gathered}
\omega_b(r_{xy})=1+h_b(x)-h_b(y)\in\{0,1,2\}, \\
r_{xy}\in S_{re}.
\end{gathered}
\]

The two auxiliary-weight functions are used in different parts of the proof: $\omega$ is defined only for requests in $S_l$, whereas $\omega_b$ is defined for \emph{all} requests in $S_{re}$, including those not served by BID-FC. A request's auxiliary weight does not indicate whether BID-FC serves it. Because $h_b(x),h_b(y)\in\{0,1\}$, the value of $\omega_b(r_{xy})$ is $0$, $1$, or $2$. In particular, every arc of $R_2$ has binary auxiliary weight zero.

The proof will compare two quantities: the total binary auxiliary weight available in $S_{re}$, and a lower bound on the binary auxiliary weight of each optimal chain. We first upper-bound the available auxiliary weight by charging it to completed long segments and extracted ordinary 2-chains.
\nopagebreak[4]

\ClaimSpace
\begin{paperlemma}\label{lem:13}

The total binary auxiliary weight $\sum_{r\in S_{re}}\omega_b(r)$ is at most $m_l+c_{2}^{pa}$.

\end{paperlemma}
\nopagebreak[4]

\begin{proof}

We partition $S_{re}$ into three types of requests: those in the completed long segments $S_l$, those in ordinary 2-chains extracted from the residual graph, and the requests left in $R_2$. We bound their binary auxiliary weights separately.

For a completed long segment $C$ of length $\ell$, Observation~\ref{obs:1} says that no residual request leaves its final vertex. By the binary-label rule, this vertex has label one. The terms $\omega_b(r)$ telescope along $C$, giving
\[
 \sum_{r\in E(C)}\omega_b(r)
 =\ell+h_b(\operatorname{start}(C))-h_b(\operatorname{end}(C))
 =\ell+h_b(\operatorname{start}(C))-1\le\ell.
\]
Thus the total binary auxiliary weight of $S_l$ is at most $m_l$.

Next consider an ordinary extracted 2-chain $x\to y\to z$ in $R_l^{ac}$. There is no residual 3-chain at this stage. Hence no residual edge can enter $x$ (it could be prepended) and none can leave $z$ (it could be appended). The removed 2-cycles form isolated components, so $x$ and $z$ are a source and a sink in the residual acyclic graph. By the binary-label rules, $h_b(x)=0$ and $h_b(z)=1$. Its total binary auxiliary weight is therefore
\[
 \omega_b(xy)+\omega_b(yz)=2+h_b(x)-h_b(z)=1.
\]
Finally, no 2-chain remains in $R_2$. The binary labels were chosen so that each remaining request has source label zero and destination label one; hence every request in $R_2$ has binary auxiliary weight zero.

The three types partition $S_{re}$ and the binary auxiliary weights are nonnegative. Adding their contributions proves
\begin{equation}
 \sum_{r\in S_{re}}\omega_b(r)\le m_l+c_2^{pa}.
\label{eq:totalomega}
\end{equation}
The extracted 2-cycles are \emph{excluded} from $S_{re}$ and are accounted for separately in Lemma~\ref{lem:15}.
\end{proof}

To turn the total-weight bound of Lemma~\ref{lem:13} into a bound on the number of served requests, we also need a lower bound on the binary auxiliary weight of each optimal chain.
\nopagebreak[4]

\ClaimSpace
\begin{paperlemma}\label{lem:14}

If a directed chain $C^{*}$ consists entirely of request arcs in $S_{re}$, then its total binary auxiliary weight satisfies $\sum_{r\in E(C^{*})}\omega_b(r)\ge|C^{*}|-1$. In particular, this holds for each optimal chain containing no request from an isolated residual 2-cycle.

\end{paperlemma}
\nopagebreak[4]

\begin{proof}

Let the vertices visited by the optimal chain be $x_0,x_1,\ldots,x_{\ell^*}$, so its requests are the successive arcs $x_{i-1}\to x_i$. All of these requests lie in $S_{re}$ by assumption, and their binary auxiliary weights are
\[
 \omega_b(x_{i-1}x_i)=1+h_b(x_{i-1})-h_b(x_i).
\]
Summing cancels every internal vertex label, even if some vertices occur more than once in the trail. Only the two endpoint labels remain:
\begin{equation}
 \sum_{r\in E(C^*)}\omega_b(r)
 =\ell^*+h_b(x_0)-h_b(x_{\ell^*})\ge\ell^*-1,
\label{eq:chainomega}
\end{equation}
where the last inequality uses $h_b\in\{0,1\}$. Note that the sum is over \emph{all} requests of the optimal chain, including requests the algorithm leaves unserved. That is why Lemma~\ref{lem:13} bounds the total binary auxiliary weight of $S_{re}$ rather than any weight collected by BID-FC.
\end{proof}

Lemma~\ref{lem:13}, equation \eqref{eq:totalomega}, and Lemma~\ref{lem:14}, equation \eqref{eq:chainomega}, bound the total available binary auxiliary weight from above and the auxiliary weight of each optimal chain from below. Comparing these two bounds, and accounting separately for the isolated 2-cycles, converts the weight argument into an upper bound on $m^{*}$. This bound will be used once all planned 2-chains have been completed.
\nopagebreak[4]

\ClaimSpace
\begin{paperlemma}\label{lem:15}

Suppose execution has completed the 3-chain phase. Let $c_2^{pl}$ be the total number of 2-chain segments \emph{selected during planning}, as defined above; these selections need not yet have been executed. Then the following two-level bound holds:
\nopagebreak[4]

\begin{equation}
2m^{*}\le T+m_l+c_{2}^{pl}.
\label{eq:B2}
\end{equation}

\end{paperlemma}
\nopagebreak[4]

\begin{proof}

Separate the isolated residual 2-cycles from the rest of the graph. Every maximal optimal service chain either uses only requests from one of the isolated residual 2-cycles or contains no request of any such cycle: the cycle components have no other incident request arcs. For each chain of the second kind, Lemma~\ref{lem:14} lower-bounds its binary auxiliary weight by its number of requests minus one. These chains use distinct requests, and all binary auxiliary weights are nonnegative. Lemma~\ref{lem:13} therefore bounds their combined contributions to $m^*-c^*$ by $m_l+c_2^{pa}$.

An isolated 2-cycle is also isolated in the original request graph, so a maximal optimal chain can use at most its two requests consecutively without including requests from another component. If it serves one request, its contribution to (number of requests)$-$(number of chains) is zero; if it serves both, that contribution is one. Hence each such cycle contributes at most one, and all $c_2^{cy}$ cycles together contribute at most $c_2^{cy}$. We conclude
\[
 m^*-c^*\le m_l+c_2^{pa}+c_2^{cy}=m_l+c_2^{pl}.
\]
The optimal schedule also satisfies $m^*+c^*\le T$ by~\eqref{eq:time}. Adding the two inequalities cancels $c^*$ and proves~\eqref{eq:B2}.
\end{proof}

The inequality compares OPT with the binary auxiliary weight of all requests in $S_{re}$, rather than attempting to match each optimal request to a request served by BID-FC. Moreover, after the extraction of all 2-chains, $R_2$ contains neither a 2-chain nor a 2-cycle. The cycles counted separately above belong to the earlier residual graph $R_l$.

We now combine the bounds according to the phase in which \emph{execution} stops. In particular, Lemma~\ref{lem:15} uses the planned 2-chain count even if execution has not reached that phase; the counting argument does not assume these requests have already been served. The four cases below exhaust the possible stopping points.
\nopagebreak[4]

\ClaimSpace
\begin{papertheorem}\label{thm:6}

For uniform unit-revenue instances with distinct endpoints, no parallel requests, and no request originating at $o$, the base BID-FC algorithm is a deterministic polynomial-time $4/5$ approximation: it returns $m\ge4m^{*}/5$.

\end{papertheorem}
\nopagebreak[4]

\begin{proof}

By Observation~\ref{obs:1}, every long segment is a directed trail; the shorter segments are chains by construction. Deletion from the planning graph makes different segments request-disjoint, and Observation~\ref{obs:4} justifies the empty-drive time reserved in execution. The execution procedure respects the time limit, so the returned schedule is feasible. If the input is empty or $T\le1$, then $m=m^{*}=0$. If every request is served, then $m=m^{*}$. We may therefore assume that $T\ge2$ and that at least one request remains unserved when the algorithm stops. To keep the integer rounding visible, define
\nopagebreak[4]

\[
D=5m-4m^{*}\in\mathbb{Z}.
\]

We prove $D\ge0$ by locating the phase where execution stops. In the first two cases the time bound, together with the four-level estimate when needed, suffices. In the last two cases we use the three- and two-level residual bounds. This division is exhaustive because execution follows the planned segments in phase order.

\medskip\noindent\textbf{Case~1. The 4-chain phase is incomplete}\par\nopagebreak[4]

Suppose the algorithm completes $c_4$ segments before it stops. Since each contains at least four requests, $m\ge4c_4$. A truncated segment exhausts the remaining time. If the next segment is not started, at most one time unit remains. In either event, Observation~\ref{obs:4} gives $T\le m+c_4+1$, and the time bound in equation \eqref{eq:time} gives
\nopagebreak[4]

\[
m^{*}\le T-1\le m+c_4\le m+\frac{m}{4}=\frac{5}{4}m.
\]

\medskip\noindent\textbf{Case~2. The 4-chain phase is complete and the 3-chain phase is incomplete}\par\nopagebreak[4]
The completed 4-chain phase serves $m_4=4c_4+m_4^{ex}$ requests. Let $c_3$ be the number of subsequently completed 3-chains and let $m_3^{tr}\in\{0,1,2\}$ count requests served from a final truncated 3-chain (zero if none was started). Observations~\ref{obs:3}--\ref{obs:4} give
\[
 m=m_4+3c_3+m_3^{tr},\qquad T\le m+c_4+c_3+1.
\]
We use two different upper bounds on $m^*$ because either can be stronger depending on the excess length $m_4^{ex}$. The elementary estimate $m^*\le T-1$ and the four-level estimate~\eqref{eq:B4} give, respectively:
\begin{align*}
 D&=5m-4m^*\ge 5m-4(T-1)
       \ge m_4^{ex}+m_3^{tr}-c_3,\\
 D&\ge5m-(3T+3m_4-7c_4)
       \ge -m_4^{ex}+3c_3+2m_3^{tr}-3.
\end{align*}
If $m_4^{ex}+m_3^{tr}\ge c_3$, the first estimate proves $D\ge0$. Otherwise integrality gives $m_4^{ex}+m_3^{tr}\le c_3-1$, necessarily with $c_3\ge1$. The second estimate then implies
\[
 D\ge 2c_3+3m_3^{tr}-2\ge0.
\]

\medskip\noindent\textbf{Case~3. The 3-chain phase is complete and the 2-chain phase is incomplete}\par\nopagebreak[4]
The completed long segments account for $m_l$ service drives and $c_l$ empty drives. Write the remaining budget as
\[
 t_2=T-m_l-c_l=3c_2+t_r,\qquad t_r\in\{0,1,2\}.
\]
Because execution stops before completing all planned 2-chains, $c_2=\lfloor t_2/3\rfloor$ counts the 2-chain segments it serves in full, and $c_2<c_2^{pl}$. The remaining budget $t_r$ permits one request of the next 2-chain precisely when $t_r=2$. Since this phase is incomplete, the next planned 2-chain exists whenever needed. Consequently,
\[
 m_2=2c_2+\left\lfloor\frac{2t_r}{3}\right\rfloor,
 \qquad m=m_l+m_2,\qquad c_2<c_2^{pl}.
\]
The three-level bound~\eqref{eq:B3}, followed by $T=m_l+c_l+t_2$, gives
\begin{align*}
 3D=15m-12m^*
 &\ge15(m_l+m_2)-4\left(2T+\frac32(m_l-c_l)\right)\\
 &=m_l-2c_l+15m_2-8t_2\\
 &=2c_4+c_3+m_4^{ex}+6c_2+a(t_r),
\end{align*}
where $m_l=4c_4+3c_3+m_4^{ex}$, $c_l=c_4+c_3$, and
\[
 a(t_r)=15\left\lfloor\frac{2t_r}{3}\right\rfloor-8t_r,
 \qquad (a(0),a(1),a(2))=(0,-8,-1).
\]
For $t_r=0$, the resulting lower bound on $3D$ is nonnegative; for $t_r=2$ it is at least $-1$. For $t_r=1$ and $c_2\ge1$, it is at least $6-8=-2$. These lower bounds need not themselves be nonnegative: $D$ is an integer, and $D<0$ would imply $3D\le-3$. A lower bound on $3D$ of $-2$ or $-1$ already rules this out. Therefore $D\ge0$ in all three subcases.

The preceding argument does not cover $t_r=1$ and $c_2=0$: its lower bound could then be $-8$. This is exactly the case $t_2=1$. Here $m=m_l$ and $T=m_l+c_l+1$. Applying $m^*\le T-1$ and the four-level bound~\eqref{eq:B4} independently gives
\begin{align*}
 D&\ge5m_l-4(T-1)=m_4^{ex}-c_3,\\
 D&\ge5m_l-(3T+3m_4-7c_4)
       =-m_4^{ex}+3c_3-3.
\end{align*}
The first estimate proves $D\ge0$ if $m_4^{ex}\ge c_3$. Otherwise $m_4^{ex}\le c_3-1$, so $c_3\ge1$ and the second estimate gives $D\ge2c_3-2\ge0$. This completes Case~3.

\medskip\noindent\textbf{Case~4. The 2-chain phase is complete}\par\nopagebreak[4]

Write $c_2$ for the number of 2-chain segments served in full during execution. In Case~4, all planned 2-chain segments have been executed, hence $c_2=c_2^{pl}$, where $c_2^{pl}$ was defined after Lemma~\ref{lem:12} and is the number selected during planning.

Suppose the algorithm subsequently serves $m_1$ singleton requests and stops with $t_e\in\{0,1\}$ time units unused. As above, assume that some requests remain unserved; otherwise, the guarantee is immediate. By Observation~\ref{obs:4}, one empty drive precedes each segment, so
\nopagebreak[4]

\[
\begin{gathered}
m=m_l+2c_2+m_1, \\
T=m_l+c_l+3c_2+2m_1+t_e.
\end{gathered}
\]

Lemma~\ref{lem:15}, equation \eqref{eq:B2}, now gives
\nopagebreak[4]

\[
2m^{*}\le T+m_l+c_2=2m+c_l+t_e.
\]

Because $m$ and $m^*$ are integers,
\nopagebreak[4]

\[
m^{*}-m\le\left\lfloor\frac{c_l+t_e}{2}\right\rfloor\le\left\lceil\frac{c_l}{2}\right\rceil.
\]

If $c_l=0$, the inequality $2m^{*}\le2m+t_e$ and integrality imply $m^{*}\le m$. If $c_l\ge2$, every long segment contains at least three requests by construction and Observation~\ref{obs:3}, so
\nopagebreak[4]

\[
4\left\lceil\frac{c_l}{2}\right\rceil\le3c_l\le m_l\le m,
\]

\nopagebreak[4]

\[
4m^{*}\le4m+4\left\lceil\frac{c_l}{2}\right\rceil\le5m.
\]

If $c_l=1$ and $m\ge4$, then $m^{*}\le m+1\le5m/4$. It remains to consider $c_l=1$ and $m=3$. These equalities force $m_l=3$, $c_2=m_1=0$, and $T\le5$. The 4-chain phase was completed without serving a segment, so the initial graph contained no 4-chain. Lemma~\ref{lem:11}, equation \eqref{eq:B4}, with $m_4=c_4=0$, therefore yields
\nopagebreak[4]

\[
4m^{*}\le3T\le15.
\]

Integrality of $m^{*}$ gives $m^{*}\le3=m$. The four cases account for every stopping condition, including truncation of a planned segment and termination with zero or one time unit unused. Hence
\nopagebreak[4]

\[
m\ge\frac{4}{5}m^{*}.
\]

Together with the polynomial running time in Theorem~\ref{thm:5}, this completes the proof of the theorem.
\end{proof}

The preceding proof applies to every choice permitted by the algorithm. The following example shows that the factor cannot be improved for the resulting family of permitted executions. It does not assert that a particular fixed tie-breaking rule always produces the example's unfavorable choice.
\nopagebreak[4]

\ClaimSpace
\begin{paperlemma}\label{lem:16}

The $4/5$ approximation guarantee of BID-FC is tight over the choices permitted by the algorithm.

\end{paperlemma}
\nopagebreak[4]

\begin{proof}

Take two vertex-disjoint directed paths, one with four request edges and the other with five, and put the origin at a separate location. No request starts at the origin; set $T=6$. Both path sources have in-degree zero in the initial graph. The source-priority rule therefore permits BID-FC to choose the four-request path as its first 4-chain seed.

That seed cannot be extended or joined to a short cycle, so the first planned segment has four requests. Executing it takes one unit for the initial empty drive and four units for service. With only one unit left, the server cannot enter and serve a request from the other component, and hence $m=4$.

The optimum instead spends one unit reaching the five-request path and then serves all five requests consecutively, finishing at time six. It cannot serve six requests within this budget because an initial empty drive is mandatory. Thus $m^*=5$ and $m/m^*=4/5$. This proves tightness for the \emph{permitted choices} of BID-FC; it makes no claim that every deterministic tie-breaking rule selects the unfavorable path.
\end{proof}

\section{Removing the Uniform-Case Restrictions}\label{sec:origin-extension}

We now remove the two assumptions that limit the base BID-FC theorem relative to the uniform request model of Anthony et al.~\cite{ref1}: uniqueness of ordered endpoint pairs and exclusion of requests beginning at the server's origin. Throughout this section, every request still has distinct endpoints, so its service takes one unit of time. The construction uses only a constant-size prefix guess and the already proved base guarantee.

\subsection{Allowing parallel requests}

\ClaimSpace
\begin{paperlemma}\label{lem:multi-bidfc}
The $4/5$ guarantee of the base BID-FC algorithm remains valid for loop-free directed \emph{multigraphs} when no request originates at the server's initial location. Parallel request copies are treated as distinct request identities.
\end{paperlemma}
\begin{proof}
We check the graph properties used in the proof of Theorem~\ref{thm:6}. A chain is a directed trail: no request identity is repeated, but locations may repeat. All seed selections, extensions, cycle splices and rotations remove or rearrange individual request identities. The termination properties of Extend (Observation~\ref{obs:1}) and the endpoint-disjointness argument (Observation~\ref{obs:2}) therefore remain unchanged for multigraphs. The selected segments remain request-disjoint.

The residual-cycle and residual-2-chain arguments need explicit checking when parallel request arcs are present. After the 4-chain phase, no trail of length four remains; after the 3-chain phase, no trail of length three remains. Since self-loops are excluded, every remaining simple directed cycle has length two or three at the former stage, and length two at the latter. Any such cycle meeting a completed long segment would have been available for splicing when Extend terminated on that segment: all of its request identities are still residual. Thus Observation~\ref{obs:5} remains true.

After the 3-chain phase, a residual directed 2-cycle $u\to v\to u$ cannot have any additional incident request. Such a request, including a parallel copy of a cycle arc, can be combined with the two distinct cycle requests into a three-request directed trail, contradicting the completed 3-chain phase. Thus the residual 2-cycles are isolated two-request components as required by Lemmas~\ref{lem:13}--\ref{lem:15}. Likewise, each ordinary residual 2-chain starts at a source and ends at a sink; otherwise an additional incoming or outgoing request would create a three-request trail.

The other steps---residual-chain concatenation, labeling, convexity, telescoping, the time count, and the four stopping cases---refer only to request identities and the properties just verified. None requires an ordered endpoint pair to contain only one request. Theorem~\ref{thm:6}'s proof therefore applies to the multigraph case. 
\end{proof}

\subsection{Allowing requests to start at the origin}

The base analysis charges one unit of empty travel to enter each planned segment, including the first. That accounting may overestimate time when a request starts at the original origin. To retain the base proof unchanged, we first enumerate four served requests and then run BID-FC from a fresh artificial origin on the remaining requests. In the branch matching an optimal prefix, removing one request from the remaining optimal schedule covers the possible extra entry unit, and the four guessed requests preserve the overall $4/5$ ratio.

For an ordered sequence $P=(\alpha_1,\ldots,\alpha_j)$ of distinct requests, let $L_o(P)$ be the minimum time needed to serve these requests \emph{in the displayed order}, starting at the actual origin $o$. For $j\ge1$, the uniform metric gives
\[
L_o(P)=j+\mathbf{1}[o\ne s_{\alpha_1}]
  +\sum_{i=1}^{j-1}\mathbf{1}[f_{\alpha_i}\ne s_{\alpha_{i+1}}],
\]
where $\mathbf{1}[A]$ is $1$ if $A$ is true and $0$ otherwise; set $L_o(\varnothing)=0$. Each request takes one unit of service time, and an empty journey takes one unit precisely when its endpoints differ. Introduce an artificial location $z$, distinct from all original locations and incident to no request, at distance one from every original location. In Algorithm~\ref{alg:prefix-four}, $\mathit{best}$ always stores an \emph{ordered feasible request sequence}, not just its length.

\begin{algorithm}[!htbp]
\caption{PREFIX-FOUR-BID-FC}\label{alg:prefix-four}
\small
\noindent\textbf{Input:} A uniform unit-revenue instance with distinct endpoints; parallel requests and requests starting at $o$ allowed\par
\noindent\textbf{Output:} A feasible schedule of at least $4/5$ of the optimum number of requests\par\smallskip
\AlgorithmLine{1}{0}{By exhaustive enumeration, find a longest feasible ordered sequence of at most three distinct requests (allowing the empty sequence); set $\mathit{best}$ to this sequence.}{}
\AlgorithmLine{2}{0}{\textbf{for} each ordered four-request sequence $P$ of distinct request identities do}{}
\AlgorithmLine{3}{1}{Compute $d=L_o(P)$; \textbf{if} $d>T$ then continue.}{}
\AlgorithmLine{4}{1}{Make a fresh residual instance with request set $S\setminus\{\alpha_1,\ldots,\alpha_4\}$ and artificial origin $z$, incident to no request.}{}
\AlgorithmLine{5}{1}{Run the multigraph version of BID-FC with origin $z$ and deadline $T-d$; obtain sequence $Q$.}{}
\AlgorithmLine{6}{1}{Set $C=P\circ Q$, the concatenation of the two sequences. If $|C|>|\mathit{best}|$, set $\mathit{best}\gets C$.}{}
\AlgorithmLine{7}{0}{\textbf{end for}; return $\mathit{best}$.}{}
\end{algorithm}

For every feasible prefix $P$, the sequence $P\circ Q$ is feasible from $o$: if $Q$ is nonempty, the empty journey from the final location of $P$ to its first pickup takes at most the one unit that BID-FC charges for leaving the artificial origin $z$. Hence Step~6 compares feasible candidate sequences by their numbers of requests.

\ClaimSpace
\begin{papertheorem}\label{thm:full-bidfc}
There is a deterministic polynomial-time $4/5$-approximation algorithm for uniform unit-revenue Dial-a-Ride in which every request has distinct endpoints, \emph{parallel requests are allowed}, and \emph{requests may originate at the initial server location}. PREFIX-FOUR-BID-FC is such an algorithm; its running time is $O(n^4|V|+n^9)$ elementary operations using the base implementation of Theorem~\ref{thm:5}, where $n=|S|$.
\end{papertheorem}
\begin{proof}
Fix an optimal schedule serving $m^*$ requests. If $m^*\le3$, enumeration in line 1 finds an optimum schedule. Otherwise let $P$ be the first four requests in optimal service order. The algorithm enumerates this particular sequence. Write $d=L_o(P)$, $p=f_{\alpha_4}$, $r=m^*-4$ and $B=T-d$. As $P$ may be executed by shortest empty drives, $d$ is no greater than the completion time of its fourth request in the chosen optimal schedule. Thus the remaining $r$ requests of OPT are executable from $p$ in time at most $B$.

Suppose first that $r\ge1$. Delete the \emph{last} request of that remaining schedule. This saves at least one unit of service time, without altering the previous service order. Starting the shortened schedule from the fresh origin $z$ requires at most one extra unit of empty travel: its first source is an original location, at distance one from $z$, whereas starting from $p$ costs either zero or one unit. Consequently, the residual instance with origin $z$ and deadline $B$ has an optimum of at least $r-1$ requests. If $r=0$, its empty schedule is feasible and its optimum is at least zero.

By Lemma~\ref{lem:multi-bidfc}, BID-FC returns at least $\frac45\max\{r-1,0\}$ requests on this residual instance. This sequence can be executed after $P$ within the deadline: the empty drive from $p$ to its first source costs at most the drive from $z$ to that source, and all later services and empty drives cost the same. Thus the candidate obtained from this particular prefix serves at least
\[
4+\frac45\max\{r-1,0\}\ \ge\ 4+\frac45(r-1)
\ =\ \frac45(r+4)=\frac45m^*.
\]
For $r=0$ the inequality also holds (and the four-request prefix is optimal). Because the algorithm selects the best candidate, it achieves the claimed ratio.

There are at most $n(n-1)(n-2)(n-3)=O(n^4)$ ordered four-request prefixes. Computing their durations and constructing the residual instances takes polynomial time. The base BID-FC implementation uses $O(|V|+n^5)$ elementary operations for each prefix, including the additional artificial vertex. Thus $O(n^4|V|+n^9)$ is a valid conservative bound. Deterministic tie-breaking is permitted because the base guarantee holds for every choice. 
\end{proof}

The prefix construction does not improve the $4/5$ ratio of the base algorithm, nor does Lemma~\ref{lem:16} show that the extended algorithm has a tight $4/5$ ratio. Its role is to obtain that ratio on the broader uniform unit-revenue model. The distinct-endpoints assumption remains necessary for the one-unit service-time accounting used by the reduction.

\section{Conclusion}
We have established a deterministic $4/5$-approximation for unit-revenue uniform Dial-a-Ride with distinct-endpoint, individually identified request arcs, including parallel requests and origin-starting requests. The lower bound showing that a permitted base-algorithm execution can attain $4/5$ does not establish tightness for the full prefix-extension algorithm. The same methods do not directly handle zero-duration self-loop requests.
\section*{Acknowledgments}
During the preparation of this work, the authors used ChatGPT (OpenAI) to explore possible proof strategies, suggest candidate lemmas, organize mathematical arguments, and improve the exposition. The authors reviewed the AI-assisted material and take full responsibility for the content, mathematical statements, and proofs presented in this paper.

\section*{Statements and Declarations}
\noindent\textbf{Funding.} This study was funded by the National Natural Science Foundation of China
(Grants 12471301, 12401422).\par\smallskip
\noindent\textbf{Competing interests.} The authors declare that they have no competing interests.\par\smallskip
\noindent\textbf{Author contributions.} Yong Chen initiated the study of the problem. Junhui Ye, Yong Chen, and Zhi-Zhong Chen jointly developed and analyzed an initial $3/4$-approximation algorithm and contributed to the design and analysis of the improved $4/5$-approximation algorithm. All three authors carefully reviewed and verified the mathematical arguments and proofs in the manuscript.\par\smallskip
\noindent\textbf{Data and code availability.} The paper presents theoretical algorithms and proofs and does not rely on an empirical dataset. 
%\emph{[Authors: specify whether supporting implementation code is available; otherwise state ``Not applicable'' if appropriate.]}
\par\smallskip
\noindent\textbf{Ethics approval and consent.} Not applicable; this work involves no human participants or animals.

\end{document}